\documentclass[runningheads]{llncs}

\usepackage[T1]{fontenc}
\usepackage{newtxtext}
\usepackage{amsmath}
\usepackage[varvw]{newtxmath}
\usepackage{graphicx}
\usepackage{booktabs}
\usepackage{adjustbox}
\usepackage{multirow}
\usepackage{makecell}
\usepackage{xcolor}
\usepackage{url}
\usepackage[hidelinks]{hyperref}
\usepackage{cite}

\newcommand{\rotateddataset}[1]{%
  \raisebox{-1.9pt}[\height][\depth]{\rotatebox[origin=c]{90}{#1}}%
}

\begin{document}

\title{Beyond Two-Tower, Back to Local: Reproducing and Benchmarking ContextGNN for Top-K Recommendation}
\titlerunning{Reproducing and Benchmarking ContextGNN for Top-K Recommendation}

\author{Cosimo Curri\inst{1}\fnmsep\thanks{These authors contributed equally.}\orcidID{0009-0007-7403-8561} \and
Selma Jawhari Idrissi\inst{1}\fnmsep\textsuperscript{$\star$}\orcidID{0009-0006-4899-179X} \and
Daniele Malitesta\inst{2}\fnmsep\textsuperscript{$\star$}\orcidID{0000-0003-2228-0333} \and
Alejandro Ariza-Casabona\inst{3}\orcidID{0000-0002-3388-2316} \and
Nikos Kanakaris\inst{4}\fnmsep\thanks{The work does not relate to the author's position at Amazon.}\orcidID{0000-0001-9352-5807} \and
Tommaso Di Noia\inst{1}\orcidID{0000-0002-0939-5462} \and
Fedelucio Narducci\inst{1}\orcidID{0000-0002-9255-3256}}

\authorrunning{C. Curri et al.}

\institute{Politecnico di Bari, Bari, Italy\\
\email{\{c.curri,s.jawhariidrissi\}@studenti.poliba.it}\\
\email{\{tommaso.dinoia,fedelucio.narducci\}@poliba.it}
\and
LUISS Guido Carli University, Rome, Italy\\
\email{dmalitesta@luiss.it}
\and
University of Barcelona, CLiC-UBICS, Barcelona, Spain\\
\email{alejandro.ariza14@ub.edu}
\and
Amazon Web Services, Seattle, United States\\
\email{nikosk@amazon.com}}

\maketitle

\begin{abstract}

ContextGNN is a recent recommendation framework that extends standard two-tower architectures by explicitly incorporating contextual information. It combines local pair-wise scoring over sampled user contexts with global two-tower scoring across the full item space. Although the original work reports strong results on relational and temporal recommendation tasks, its preliminary results on static link prediction, i.e., top-$K$ recommendation, are less competitive. To understand this limitation, we focus this replication study on the static top-$K$ setting. First, we reproduce the original static top-$K$ evaluation of ContextGNN, obtaining results close to those reported in the original study. Then, we extend the evaluation to two additional datasets and evaluate the full model and its local and global branches separately to understand their contributions to recommendation performance. After that, we examine how these contributions vary under different neighbor sampling settings, GNN depths, and input features. We extend this analysis to four architectural and training choices: (i) the GNN backbone, (ii) the local-global fusion strategy, (iii) the contrastive learning objective, and (iv) hard negative mining. Finally, we assess whether our conclusions hold for users with varying training interactions. Across the evaluated datasets, the reproduced model and many competitive variants show similar performance for the full model and its local branch, while the global branch remains substantially weaker. Learned fusion can benefit from combining both scores, but does not consistently surpass the reproduced model. All in all, our results highlight the predominance of local re-ranking over sampled candidates in the static setting.


\end{abstract}

\section{Introduction and Motivations}
\label{sec:introduction}

Two-tower recommender systems~\cite{DBLP:conf/icdm/HuKV08,DBLP:journals/computer/KorenBV09,DBLP:conf/www/HeLZNHC17,DBLP:journals/ijon/ChenW26a} learn separate user and item representations and score their interaction through an inner product, enabling scalable inference with precomputed embeddings. However, these representations remain largely pair-agnostic and cannot explicitly capture contextual information from user-item patterns~\cite{DBLP:conf/iclr/YuanZHNHSSHLLF25}.

To address these limitations, the authors from~\cite{DBLP:conf/iclr/YuanZHNHSSHLLF25} propose ContextGNN, a recommendation framework designed to move beyond traditional two-tower architectures by combining local pair-wise scoring with global two-tower scoring over the entire item space. More specifically, ContextGNN uses a graph neural network (GNN)~\cite{DBLP:journals/tnn/ScarselliGTHM09,DBLP:conf/nips/HamiltonYL17} to compute representations for the target user and the items in its sampled neighborhood. The overall architecture then combines two scoring components: (i) a local branch that computes pair-wise scores from these representations, and (ii) a global two-tower branch that scores the entire item catalog using the GNN-based user representation and learned item embeddings\footnote{In the rest of the paper, for brevity, we refer to the complete ContextGNN architecture as ``Full'', and to the two inference modes that use only the local or global scoring component as ``Local’’ and ``Global’’, respectively.}. For items in the sampled neighborhood, the local score replaces the global one; the remaining items retain their global scores. This allows ContextGNN to use local context when available while preserving catalog-wide scoring.

From a methodological viewpoint, ContextGNN is framed within the emerging relational deep learning paradigm~\cite{DBLP:conf/icml/FeyHHLR0YYL24,DBLP:conf/kdd/DwivediKHL25}, where recommendation data are naturally relational and often evolve over time. Accordingly, the authors \cite{DBLP:conf/iclr/YuanZHNHSSHLLF25} primarily evaluate the model on temporally aware recommendation tasks from the RelBench benchmark~\cite{DBLP:conf/nips/0001RHHHDFLYZHL24}, where it achieves strong recommendation accuracy while maintaining relatively low computational overhead. Nevertheless, the original study also reports preliminary experiments in the classical top-$K$ recommendation setting, referred to as ``static link prediction'' to distinguish it from the temporal tasks considered in RelBench. Interestingly, the reported results on Amazon-Book~\cite{DBLP:conf/www/HeM16,DBLP:conf/sigir/Wang0WFC19} suggest that ContextGNN is less effective in this static regime, with established methods achieving comparable or superior performance.

Motivated by these preliminary results, we decide to focus especially on the static top-$K$ setting. Our main purpose is to investigate whether and how local-global scoring contributes to ContextGNN's limited effectiveness. Concretely, we conduct a detailed replicability study and assess whether combining the two scoring components offers benefits over their separate use through several architectural variants, including modifications suggested by the original authors and extensions proposed in this work.

Our contributions can be summarized as follows. First, we reproduce ContextGNN's original static top-$K$ evaluation and extend it to Gowalla~\cite{DBLP:conf/kdd/ChoML11,DBLP:conf/sigir/Wang0WFC19} and Yelp2018~\cite{yelp-open-dataset,DBLP:conf/sigir/Wang0WFC19}, examining the contributions of its local and global branches to the final ranking. Second, we investigate how neighbor sampling, GNN depth, and input features affect the observed behavior. Third, we study alternative GNN backbones~\cite{DBLP:conf/sigir/Wang0WFC19, DBLP:conf/sigir/0001DWLZ020}, local-global fusion strategies, graph contrastive learning~\cite{DBLP:conf/sigir/WuWF0CLX21,DBLP:journals/tkde/YuXCCHY24}, and hard negative mining to assess whether these changes alter the main observations. Finally, we test whether the observed behavior holds for users with different numbers of training interactions.

Across the proposed experiments, the reproduced model and many competitive variants show similar Full and Local performance, while Global remains substantially weaker. Learned fusion offers evidence of complementary scoring, but does not consistently yield higher Full performance than the reproduced model. In summary, our findings suggest that local re-ranking largely drives the reproduced model's performance in this setting. Our complete codebase to replicate the results described in this work is accessible at: \url{https://github.com/sisinflab/ContextGNN-TopK-Reproducibility}.
\section{Experimental Protocol}
\label{sec:experimental-protocol}

\textbf{Datasets.} We evaluate ContextGNN on three datasets: besides Amazon-Book\footnote{\url{https://github.com/xiangwang1223/neural_graph_collaborative_filtering/tree/master/Data/amazon-book}.}~\cite{DBLP:conf/www/HeM16,DBLP:conf/sigir/Wang0WFC19} (tested in the original ContextGNN paper), we use Gowalla\footnote{\url{https://github.com/xiangwang1223/neural_graph_collaborative_filtering/tree/master/Data/gowalla}.}~\cite{DBLP:conf/kdd/ChoML11,DBLP:conf/sigir/Wang0WFC19} and Yelp2018\footnote{\url{https://github.com/kuandeng/LightGCN/tree/master/Data/yelp2018}.}~\cite{yelp-open-dataset,DBLP:conf/sigir/Wang0WFC19}, following the standard train-test splits indicated in the papers and related GitHub repositories. We derive the validation from the training through frequency-aware leave-one-out at the user level. Gowalla registers 29,858 users, 40,981 items, and 1,027,370 interactions; Yelp2018 counts 31,668 users, 38,048 items, and 1,561,406 interactions; Amazon-Book contains 52,643 users, 91,599 items, and 2,984,108 interactions. For space constraints, we report full results on all three datasets for the first research question, and on rotating pairs of datasets for the subsequent analyses. Further results are available in the codebase.

\textbf{Training and evaluation.} We follow the original ContextGNN training procedure: each mini-batch samples a neighborhood around seed users and uses positive user-item interactions for supervision. These supervised edges are removed from the message-passing graph of the same mini-batch to avoid information leakage. We select the checkpoint by early stopping on Full Recall@20 in validation and then evaluate it (through Recall@20 and nDCG@20) under Full, Global, and Local inference on the test set. Each analysis uses the reproduced baseline and changes only the relevant parameters.

We report our results as means $\pm$ standard deviations over five training seeds. We use this five-seed protocol directly for all experiments, except for alternative GNN backbones, contrastive learning, and model-aware hard negative mining, where we first screen configurations using a single seed to limit computational cost and then evaluate the selected ones over five seeds.

\textbf{Implementation.} We adapt the publicly released ContextGNN implementation for static top-$K$ recommendation\footnote{\url{https://github.com/kumo-ai/ContextGNN/tree/xinwei_add_static_data_and_model_v1}.} within the Elliot~\cite{DBLP:conf/sigir/AnelliBFMMPDN21,DBLP:journals/corr/abs-2503-16661} evaluation framework. We first reproduce the original Full result on Amazon-Book, then extend the evaluation to two additional datasets and investigate the model under different experimental conditions.
\section{Can We Reproduce ContextGNN's Static Top-$K$ Results? (RQ1)}
\label{sec:baseline}

To begin with, we reproduce ContextGNN's results for static top-$K$ recommendation, following its paper and publicly available code\footnote{\url{https://github.com/kumo-ai/ContextGNN/blob/xinwei\_add\_static\_data\_and\_model\_v1/examples/static\_example.py}.}. Specifically, the original static configuration involves a 4-layer GraphSAGE~\cite{DBLP:conf/nips/HamiltonYL17}, 128-dimensional embeddings, cross-entropy loss, learning rate at $0.001$, constant node features, and neighbor-sampling widths set as $(16,16,8,8)$. Table~\ref{tab:reproduction-comparison} reports the original Full~\cite{DBLP:conf/iclr/YuanZHNHSSHLLF25} results alongside our computed recommendation results on Amazon-Book (the only tested dataset in the paper), empirically demonstrating close metric values on both Recall@20 and nDCG@20. This suggests the original results can be reproduced by leveraging the paper and codebase.

After this analysis, we decide to extend our empirical study by investigating the different contribution of Global and Local (indicating the global and local branches of the model) with respect to the overall (Full) architecture. Before deepening into the result discussion, we briefly recall the formalism behind the two inference modes \cite{DBLP:conf/iclr/YuanZHNHSSHLLF25}.

Let $\mathbf{h}_u$ be the GNN representation of user $u$, $\mathbf{e}_i$ the global embedding of item $i$, and $\mathbf{z}_i$ the local GNN representation of item $i$ when $i \in \mathcal{C}(u)$, where $\mathcal{C}(u)$ is the sampled local candidate set for user $u$. The original Full scoring rule is:
\begin{equation}
\label{eq:original}
\text{Full} \rightarrow s(u,i) =
\begin{cases}
\text{Local:} \quad \mathrm{MLP}_{\theta}(\mathbf{z}_i)
+
\langle \mathbf{h}_u, \mathbf{z}_i \rangle
+
\beta(u),
& \text{if } i \in \mathcal{C}(u),\\[0.3em]
\text{Global:} \quad \langle \mathbf{P}\mathbf{h}_u, \mathbf{e}_i \rangle
+
\alpha(u),
& \text{otherwise},
\end{cases}
\end{equation}
where $\mathrm{MLP}_{\theta}$ is a multi-layer perceptron, $\mathbf{P}$ is a linear projection, and $\alpha(u)$ and $\beta(u)$ are user-conditioned scalar offsets for the global and local branches, respectively.

\begin{table}[!t]
\centering
\caption{Replicability results of top-$K$ recommendation. The original Amazon-Book Full results are taken from~\cite{DBLP:conf/iclr/YuanZHNHSSHLLF25}, while all results with the indication  ``(ours)'' derive from our codebase and are averaged across 5 seeds. The other graph-based results are directly taken from~\cite{DBLP:conf/recsys/AnelliMPBSN23}, and not reproduced in this study. \textbf{Boldface} and \underline{underline} indicate best and second-best, respectively.}
\label{tab:reproduction-comparison}
\setlength{\tabcolsep}{3pt}
\newcommand{\meanstd}[2]{$#1 \pm #2$}
\resizebox{\textwidth}{!}{%
\begin{tabular}{@{}lcccccc@{}}
\toprule
\textbf{Model} & \multicolumn{2}{c}{\textbf{Amazon-Book}} & \multicolumn{2}{c}{\textbf{Yelp2018}} & \multicolumn{2}{c}{\textbf{Gowalla}} \\
\cmidrule(lr){2-3} \cmidrule(lr){4-5} \cmidrule(l){6-7}
& Recall@20 & nDCG@20 & Recall@20 & nDCG@20 & Recall@20 & nDCG@20 \\
\midrule
Full \cite{DBLP:conf/iclr/YuanZHNHSSHLLF25} & $0.0451$ & $0.0377$ & --- & --- & --- & --- \\
Full (ours) & \meanstd{0.0427}{0.0047} & \meanstd{0.0354}{0.0038} & \meanstd{0.0535}{0.0007} & \meanstd{0.0427}{0.0011} & \meanstd{0.1578}{0.0129} & \meanstd{0.1136}{0.0181} \\
\midrule
Global (ours) & \meanstd{0.0126}{0.0037} & \meanstd{0.0102}{0.0029} & \meanstd{0.0161}{0.0024} & \meanstd{0.0130}{0.0019} & \meanstd{0.0213}{0.0022} & \meanstd{0.0163}{0.0023} \\
Local (ours) & \meanstd{0.0429}{0.0050} & \meanstd{0.0355}{0.0040} & \meanstd{0.0536}{0.0011} & \meanstd{0.0429}{0.0014} & \meanstd{0.1576}{0.0129} & \meanstd{0.1135}{0.0180} \\
\midrule
NGCF & 0.0319 & 0.0246 & 0.0556 & 0.0452 & 0.1556 & 0.1320 \\
DGCF & 0.0384 & 0.0295 & 0.0621 & 0.0505 & 0.1736 & 0.1477 \\
LightGCN & 0.0419 & 0.0323 & 0.0629 & 0.0516 & 0.1826 & \underline{0.1545} \\
UltraGCN & \underline{0.0688} & \underline{0.0561} & \underline{0.0672} & \underline{0.0553} & \textbf{0.1863} & \textbf{0.1580} \\
GFCF & \textbf{0.0710} & \textbf{0.0584} & \textbf{0.0697} & \textbf{0.0571} & \underline{0.1849} & 0.1518 \\
\bottomrule
\end{tabular}%
}
\end{table}

Global inference ranks the entire item catalog through the two-tower scores alone. It still depends on neighbor sampling, since the GNN computes the user representation from the sampled neighborhood. Unlike standalone two-tower models, ContextGNN is trained and selected using Full scoring. For locally sampled items, the ranking loss does not directly supervise the global scores. This may help explain the weaker performance of Global, as we see in the results presented below. Local inference ranks only the items in $\mathcal{C}(u)$; items outside this sampled set are not available for local scoring. Thus, Local is a separate evaluation view, not a catalog-wide recommendation method. When fewer than $K$ eligible local items are available, the top-$K$ operation may still return excluded items, whose scores are set to $-\infty$. This may affect the reported performance of Local.

Results for our computed Full, Global, and Local are reported in the second, third, and fourth rows of Table~\ref{tab:reproduction-comparison}. To assess the behavior on additional static datasets, we also train and test these configurations on Yelp2018 and Gowalla, which were not considered in the original paper. We set the neighbor-sampling to $(16,16,16,16)$ on Yelp2018 and Gowalla following the original repository which reports extensive tuning for this parameter on all three datasets\footnote{\url{https://github.com/kumo-ai/ContextGNN/pull/27\#issue-2527170237}.}. For context, we report results also for established graph-based recommenders~\cite{DBLP:conf/sigir/Wang0WFC19, DBLP:conf/sigir/WangJZ0XC20, DBLP:conf/sigir/0001DWLZ020, DBLP:conf/cikm/MaoZXLWH21, DBLP:conf/cikm/ShenWZSZLL21} from~\cite{DBLP:conf/recsys/AnelliMPBSN23} on the same datasets and splits. These are external references, not independently reproduced results or a controlled head-to-head comparison.

Results suggest some interesting trends to highlight. Across the three datasets, Full and Local perform similarly, while Global appears much weaker under both metrics. Although Full and Local outperform some external reference models on Amazon-Book, the strongest external approaches report higher scores on all three datasets. This performance gap motivates our subsequent investigation of the local-global mechanism.
\section{How Does the Sampled Context Affect Ranking? (RQ2)}
\label{sec:structural-analysis}

To test whether the Full-Local similarity observed for the reproduced baseline depends on the sampled context, we decide to vary the GNN depth and neighbor-sampling width. Both choices affect the items available for Local scoring and the GNN representations used by both branches. Since our graph is bipartite, the first two sampling hops can only reach the target user's training items and other users. Thus, at least three hops are needed to reach unseen items. The sampling width determines how many neighbors can be sampled at each hop, while the sampling depth follows the GNN depth in our experiments. Table~\ref{tab:neighbor-sampling-ranking} reports Recall@20 and nDCG@20 under Full, Global, and Local inference, with the reproduced baseline at the beginning of each dataset block. For this analysis, the considered datasets are Amazon-Book and Yelp2018.

\begin{table*}[!t]
  \caption{ContextGNN performance across GNN depths and neighbor-sampling widths. Each tuple specifies the maximum number of neighbors sampled per GNN layer; its length gives the GNN depth. The first row for each dataset corresponds to the reproduced baseline.}
  \label{tab:neighbor-sampling-ranking}
  \setlength{\tabcolsep}{3pt}
  \centering
  \begin{adjustbox}{max width=\textwidth}
  \begin{tabular}{cccccccc}
    \toprule
    & \textbf{Widths} & \multicolumn{3}{c}{\textbf{Recall@20}} & \multicolumn{3}{c}{\textbf{nDCG@20}} \\
    \cmidrule(lr){3-5} \cmidrule(lr){6-8}
    & & Full & Global & Local & Full & Global & Local \\
    \midrule
      \multirow{6}{*}{\rotateddataset{Amazon-Book}}
      & $(16,16,8,8)$
      & $\mathbf{0.0427 \pm 0.0047}$ & $0.0126 \pm 0.0037$ & $\mathbf{0.0429 \pm 0.0050}$
      & $\mathbf{0.0354 \pm 0.0038}$ & $0.0102 \pm 0.0029$ & $\mathbf{0.0355 \pm 0.0040}$ \\ \cmidrule(lr){2-8}
      & $(4,4)$
      & $0.0266 \pm 0.0005$ & $0.0266 \pm 0.0005$ & $0.0011 \pm 0.0000$
      & $0.0209 \pm 0.0005$ & $0.0209 \pm 0.0005$ & $0.0009 \pm 0.0000$ \\
      & $(8,8)$
      & $0.0295 \pm 0.0007$ & $0.0295 \pm 0.0006$ & $0.0011 \pm 0.0000$
      & $0.0230 \pm 0.0005$ & $0.0230 \pm 0.0005$ & $0.0009 \pm 0.0000$ \\
      & $(16,16)$
      & $0.0263 \pm 0.0008$ & $0.0263 \pm 0.0007$ & $0.0011 \pm 0.0000$
      & $0.0210 \pm 0.0006$ & $0.0211 \pm 0.0006$ & $0.0009 \pm 0.0000$ \\
      & $(4,4,4,4)$
      & $0.0316 \pm 0.0009$ & $\mathbf{0.0320 \pm 0.0009}$ & $0.0128 \pm 0.0003$
      & $0.0248 \pm 0.0008$ & $\mathbf{0.0249 \pm 0.0009}$ & $0.0114 \pm 0.0003$ \\
      & $(8,8,8,8)$
      & $0.0338 \pm 0.0012$ & $0.0252 \pm 0.0018$ & $0.0307 \pm 0.0006$
      & $0.0278 \pm 0.0006$ & $0.0199 \pm 0.0014$ & $0.0257 \pm 0.0005$ \\
    \midrule
      \multirow{6}{*}{\rotateddataset{Yelp2018}} & $(16,16,16,16)$
      & $\mathbf{0.0535 \pm 0.0007}$ & $0.0161 \pm 0.0024$ & $\mathbf{0.0536 \pm 0.0011}$
      & $\mathbf{0.0427 \pm 0.0011}$ & $0.0130 \pm 0.0019$ & $\mathbf{0.0429 \pm 0.0014}$ \\ \cmidrule(lr){2-8}
      & $(4,4)$
      & $0.0405 \pm 0.0003$ & $0.0406 \pm 0.0005$ & $0.0035 \pm 0.0000$
      & $0.0328 \pm 0.0005$ & $0.0329 \pm 0.0006$ & $0.0020 \pm 0.0000$ \\
      & $(8,8)$
      & $0.0435 \pm 0.0007$ & $0.0437 \pm 0.0007$ & $0.0035 \pm 0.0000$
      & $0.0350 \pm 0.0006$ & $0.0351 \pm 0.0005$ & $0.0020 \pm 0.0000$ \\
      & $(16,16)$
      & $0.0407 \pm 0.0020$ & $0.0408 \pm 0.0019$ & $0.0035 \pm 0.0000$
      & $0.0333 \pm 0.0018$ & $0.0333 \pm 0.0018$ & $0.0020 \pm 0.0000$ \\
      & $(4,4,4,4)$
      & $0.0460 \pm 0.0012$ & $\mathbf{0.0481 \pm 0.0014}$ & $0.0198 \pm 0.0005$
      & $0.0374 \pm 0.0009$ & $\mathbf{0.0390 \pm 0.0011}$ & $0.0163 \pm 0.0003$ \\
      & $(8,8,8,8)$
      & $0.0362 \pm 0.0054$ & $0.0360 \pm 0.0094$ & $0.0344 \pm 0.0035$
      & $0.0291 \pm 0.0041$ & $0.0290 \pm 0.0076$ & $0.0278 \pm 0.0027$ \\
    \bottomrule
  \end{tabular}%
  \end{adjustbox}
\end{table*}

With two layers, Full and Global perform similarly, while Local scores are close to zero regardless of the sampling width. As discussed above, only the target user's training items can be reached, and these are excluded at inference. The small non-zero Local scores may result from the top-$K$ operation discussed in Section~\ref{sec:baseline}. Nevertheless, sampling width can still affect Global performance through the GNN-based user representations. On both datasets, the configuration $(8,8)$ achieves the highest Global scores among the two-layer configurations.

With four layers, the model can reach unseen items and wider neighborhoods lead to higher Local scores. Full generally becomes closer to Local, although its performance does not always increase with width. Interestingly, with $(4,4,4,4)$, Global outperforms Full on both datasets, suggesting that replacing global scores with local ones may be counterproductive when few relevant candidates are sampled. The reproduced baseline achieves the highest Full scores on both datasets and behaves largely as a local re-ranker.
\section{Can Input Features Strengthen Global Scoring? (RQ3)}
\label{sec:feature-ablations}

The tested datasets contain user-item interactions without additional user or item attributes. As in the original static implementation, our reproduced baseline uses a single constant feature vector with all 1s for users and items. Thus, we test whether more informative node features can strengthen Global or change the Full-Local similarity.

We propose three input-feature variants, for which we need to modify the original feature encoder. ContextGNN's original encoder processes tabular columns separately and combines their representations through a residual network. With higher-dimensional inputs, this would require encoding more columns for each sampled node. Therefore, we use a simpler linear projection for all proposed variants, and keep the original encoder for the baseline. We call this ``unified'' encoding because all variants share the same encoder architecture.

\begin{table*}[!t]
  \caption{ContextGNN performance with different input features. B is the reproduced baseline with the original encoder; U is Unified constant, R is Random, and I is Informative. The three variants use the same linear encoder.}
  \label{tab:feature-ablation-ranking}
  \setlength{\tabcolsep}{3pt}
  \centering
  \begin{adjustbox}{max width=\textwidth}
  \begin{tabular}{cccccccc}
    \toprule
    & \textbf{Variant} & \multicolumn{3}{c}{\textbf{Recall@20}} & \multicolumn{3}{c}{\textbf{nDCG@20}} \\
    \cmidrule(lr){3-5} \cmidrule(lr){6-8}
    & & Full & Global & Local & Full & Global & Local \\
    \midrule
      \multirow{4}{*}{\rotateddataset{Amz-Book}} & B
      & $0.0427 \pm 0.0047$ & $0.0126 \pm 0.0037$ & $0.0429 \pm 0.0050$
      & $0.0354 \pm 0.0038$ & $0.0102 \pm 0.0029$ & $0.0355 \pm 0.0040$ \\
      \cmidrule(lr){2-8}
      & U
      & $0.0425 \pm 0.0005$ & $0.0051 \pm 0.0012$ & $0.0426 \pm 0.0008$
      & $0.0357 \pm 0.0005$ & $0.0042 \pm 0.0010$ & $0.0358 \pm 0.0007$ \\
      & R
      & $0.0420 \pm 0.0007$ & $0.0054 \pm 0.0008$ & $0.0421 \pm 0.0007$
      & $0.0353 \pm 0.0006$ & $0.0045 \pm 0.0007$ & $0.0353 \pm 0.0007$ \\
      & I
      & $\mathbf{0.0438 \pm 0.0010}$ & $\mathbf{0.0226 \pm 0.0014}$ & $\mathbf{0.0438 \pm 0.0010}$
      & $\mathbf{0.0362 \pm 0.0008}$ & $\mathbf{0.0178 \pm 0.0013}$ & $\mathbf{0.0361 \pm 0.0010}$ \\
    \midrule
      \multirow{4}{*}{\rotateddataset{Gowalla}} & B
      & $0.1578 \pm 0.0129$ & $0.0213 \pm 0.0022$ & $0.1576 \pm 0.0129$
      & $0.1136 \pm 0.0181$ & $0.0163 \pm 0.0023$ & $0.1135 \pm 0.0180$ \\
      \cmidrule(lr){2-8}
      & U
      & $0.1643 \pm 0.0020$ & $0.0071 \pm 0.0031$ & $0.1651 \pm 0.0019$
      & $0.1229 \pm 0.0023$ & $0.0052 \pm 0.0021$ & $0.1232 \pm 0.0022$ \\
      & R
      & $\mathbf{0.1691 \pm 0.0027}$ & $0.0183 \pm 0.0091$ & $\mathbf{0.1691 \pm 0.0029}$
      & $\mathbf{0.1284 \pm 0.0035}$ & $0.0137 \pm 0.0068$ & $\mathbf{0.1283 \pm 0.0039}$ \\
      & I
      & $0.1584 \pm 0.0051$ & $\mathbf{0.0256 \pm 0.0045}$ & $0.1588 \pm 0.0052$
      & $0.1195 \pm 0.0048$ & $\mathbf{0.0185 \pm 0.0031}$ & $0.1203 \pm 0.0052$ \\
    \bottomrule
  \end{tabular}
  \end{adjustbox}
\end{table*}

We define the three variants in the following. ``Unified constant'' keeps the constant input but uses the unified encoding, isolating the effect of changing the feature encoder. ``Random'' adds 18 Gaussian random features to the constant feature for each node, generated separately for users and items. ``Informative'' keeps the constant feature and adds two node degree-based features (log-degree and degree percentile) and a 16-dimensional Node2Vec representation~\cite{DBLP:conf/kdd/GroverL16} for each user and item. All additional features are computed from the training graph to avoid leakage. Random and Informative both use 19-dimensional inputs, allowing us to distinguish the effect of graph-derived information from that of feature dimensionality or encoding.

Table~\ref{tab:feature-ablation-ranking} reports the results for all feature variants on Amazon-Book and Gowalla. Unified constant preserves the qualitative Full-Local similarity observed for the baseline, although its Global scores are lower. Random yields higher scores for Full on Gowalla, but not on Amazon-Book, suggesting that additional numerical inputs may affect performance even without meaningful graph information. For Informative, the Recall@20 with Global is higher than the baseline, increasing from 0.0126 to 0.0226 on Amazon-Book and from 0.0213 to 0.0256 on Gowalla. It also achieves higher Global scores than both control variants on both datasets, suggesting a contribution from the graph-derived features beyond the change in encoding or input dimensionality. This advantage is smaller over Random on Gowalla, where Random also shows greater variability across seeds. Despite these differences, Full remains much closer to Local than to Global in both Recall@20 and nDCG@20.
\section{Does the GNN Backbone Change the Dominant Branch? (RQ4)}
\label{sec:gnn-backbone}

In this analysis, we investigate whether the Local-dominant behavior observed in the previous experiments depends on the specific message-passing backbone used by ContextGNN. This is a natural hypothesis, since prior graph-learning benchmarks have shown that different GNN backbones can lead to different behavior~\cite{DBLP:conf/wsdm/WangZS22}. ContextGNN's authors also suggest lightweight message passing as a possible improvement~\cite{DBLP:conf/iclr/YuanZHNHSSHLLF25}.

To test this hypothesis, we replace the GraphSAGE-based backbone~\cite{DBLP:conf/nips/HamiltonYL17} used in the original ContextGNN model with two popular GNN backbones for top-$K$ recommendation: NGCF~\cite{DBLP:conf/sigir/Wang0WFC19} and LightGCN~\cite{DBLP:conf/sigir/0001DWLZ020}. These alternatives implement different propagation mechanisms. NGCF propagates transformed neighbor signals and includes element-wise interaction terms along the user-item graph. LightGCN uses linear neighborhood propagation without feature transformations or nonlinear activations.

Table~\ref{tab:backbone-ranking} compares the reproduced GraphSAGE baseline with NGCF and LightGCN, retaining the original tuned sampling configuration for GraphSAGE as a fixed reference (Section~\ref{sec:baseline}) and using grid-search for the newly introduced backbones. GraphSAGE and NGCF use four layers with sampling widths $(16,16,16,16)$ on both datasets; conversely, LightGCN uses two layers with widths $(16,16)$ on Yelp2018 and three layers with widths $(16,16,16)$ on Gowalla.

\begin{table*}[!t]
  \caption{ContextGNN performance with different GNN backbones. GraphSAGE is the reproduced baseline.}
  \label{tab:backbone-ranking}
  \setlength{\tabcolsep}{3pt}
  \centering
  \begin{adjustbox}{max width=\textwidth}
  \begin{tabular}{lccccccc}
    \toprule
    & \textbf{Backbone} & \multicolumn{3}{c}{\textbf{Recall@20}} & \multicolumn{3}{c}{\textbf{nDCG@20}} \\
    \cmidrule(lr){3-5} \cmidrule(lr){6-8}
    & & Full & Global & Local & Full & Global & Local \\
    \midrule
      \multirow{3}{*}{\rotateddataset{Yelp2018}} & GraphSAGE
      & $\mathbf{0.0535 \pm 0.0007}$ & $0.0161 \pm 0.0024$ & $\mathbf{0.0536 \pm 0.0011}$
      & $\mathbf{0.0427 \pm 0.0011}$ & $0.0130 \pm 0.0019$ & $\mathbf{0.0429 \pm 0.0014}$ \\
     \cmidrule(lr){2-8}
     & LightGCN
      & $0.0499 \pm 0.0021$ & $\mathbf{0.0499 \pm 0.0024}$ & $0.0035 \pm 0.0000$
      & $0.0401 \pm 0.0018$ & $\mathbf{0.0399 \pm 0.0019}$ & $0.0020 \pm 0.0000$ \\
      & NGCF
      & $0.0455 \pm 0.0021$ & $0.0061 \pm 0.0017$ & $0.0481 \pm 0.0007$
      & $0.0358 \pm 0.0025$ & $0.0051 \pm 0.0016$ & $0.0392 \pm 0.0003$ \\
    \midrule
      \multirow{3}{*}{\rotateddataset{Gowalla}} & GraphSAGE
      & $0.1578 \pm 0.0129$ & $\mathbf{0.0213 \pm 0.0022}$ & $0.1576 \pm 0.0129$
      & $0.1136 \pm 0.0181$ & $\mathbf{0.0163 \pm 0.0023}$ & $0.1135 \pm 0.0180$ \\
      \cmidrule(lr){2-8}
      & LightGCN
      & $0.1337 \pm 0.0114$ & $0.0018 \pm 0.0011$ & $0.1370 \pm 0.0049$
      & $0.1088 \pm 0.0114$ & $0.0015 \pm 0.0010$ & $0.1121 \pm 0.0052$ \\
      & NGCF
      & $\mathbf{0.1621 \pm 0.0017}$ & $0.0069 \pm 0.0021$ & $\mathbf{0.1627 \pm 0.0016}$
      & $\mathbf{0.1240 \pm 0.0039}$ & $0.0053 \pm 0.0015$ & $\mathbf{0.1245 \pm 0.0037}$ \\
    \bottomrule
  \end{tabular}%
  \end{adjustbox}
\end{table*}

Results for LightGCN are consistent with the structural behavior in Section~\ref{sec:structural-analysis}. On Yelp2018, Full and Global Recall@20 are nearly identical (both $0.0499$), while Local reaches only $0.0035$. This is expected with two sampling hops, which do not reach unseen items. With three hops on Gowalla, unseen candidates can be reached and the opposite behavior emerges. Full and Local reach $0.1337$ and $0.1370$ Recall@20, while Global reaches only $0.0018$. The same pattern holds for nDCG@20. However, these configurations differ in both sampling depth and dataset, making it difficult to isolate the effect of the backbone. NGCF also remains much closer to Local than to Global on both datasets and for both metrics. On Gowalla, NGCF yields slightly higher Recall@20 for Full than GraphSAGE, but not higher scores for Global. Overall, changing the backbone in these selected configurations does not consistently yield complementary ranking benefits.
\section{Can Learned Fusion Better Combine Both Branches? (RQ5)}
\label{sec:fusion-gate}

As a next step, we test whether the original Full scoring rule (Equation~\ref{eq:original}) helps explain the behavior observed for the reproduced baseline. To do so, we replace its selective assignment of Local and Global scores with a learned interpolation for each sampled user-item pair. This test is motivated by the following behavior of the original scoring rule. That is, for locally sampled items, Full uses only the Local score, although the Global score is still computed. For these items, the ranking loss does not backpropagate directly through the corresponding Global logit. When the sampled neighborhood contains many relevant candidates for the final top-$K$, Full inference can therefore become mainly driven by Local without benefiting from Global scores for those candidates.

Motivated by this, we introduce a learned gate that assigns an adaptive scalar weight to every sampled local candidate, allowing the Full score to interpolate between the Local pair-wise score and the Global two-tower score. We also remove the original user-conditioned offsets (Equation~\ref{eq:original}) instead of combining them with the learned gate. Thus, performance changes cannot be attributed to the gate alone.

Let $s^{\mathrm{G}}(u,i)$ and $s^{\mathrm{L}}(u,i)$ denote the Global and Local scores in Equation~\ref{eq:original} without the offsets $\alpha(u)$ and $\beta(u)$, respectively. The learned Full score is:
\begin{equation}
s^{\mathrm{F}}(u,i)
=
\begin{cases}
g_{ui}s^{\mathrm{L}}(u,i)
+
(1-g_{ui})s^{\mathrm{G}}(u,i),
& \text{if } i \in \mathcal{C}(u),\\
s^{\mathrm{G}}(u,i),
& \text{otherwise,}
\end{cases}
\label{eq:fusion-gate-full}
\end{equation}
where $g_{ui}$ is a learnable interpolation weight for the Local and Global scores. 

On such a basis, we consider three parameterizations, namely, RepGate, ScoreGate, and TempGate, with corresponding outputs $g_{ui}^{\mathrm{Rep}}$, $g_{ui}^{\mathrm{Score}}$, and $g_{ui}^{\mathrm{Temp}}$ and separate MLP parameters $\psi_{\mathrm{Rep}}$, $\psi_{\mathrm{Score}}$, and $\psi_{\mathrm{Temp}}$. RepGate passes the concatenated local user and item representations to an MLP:
\begin{equation}
g^{\mathrm{Rep}}_{ui}
=
\sigma
\left(
\mathrm{MLP}_{\psi_{\mathrm{Rep}}}
\left(
[\mathbf{h}_u \Vert \mathbf{z}_i]
\right)
\right),
\qquad i \in \mathcal{C}(u),
\label{eq:fusion-gate-v1}
\end{equation}
where $\sigma(\cdot)$ is the sigmoid function, which constrains the gate value to $(0,1)$. ScoreGate uses the difference between the Local and Global scores, the user representation, its global projection, and the local item representation. We apply layer normalization ($\mathrm{LN}$)~\cite{DBLP:journals/corr/BaKH16} to each of these representations and to their concatenation:
\begin{equation}
\begin{aligned}
\Delta_{ui}
&=
s^{\mathrm{L}}(u,i)-s^{\mathrm{G}}(u,i),
\\
\mathbf{q}_{ui}
&=
\mathrm{LN}
\left(
[
\mathrm{LN}_{L}(\mathbf{h}_u)
\Vert
\mathrm{LN}_{G}(\mathbf{P} \mathbf{h}_u)
\Vert
\mathrm{LN}_{I}(\mathbf{z}_i)
]
\right),
\\
g^{\mathrm{Score}}_{ui}
&=
\sigma
\left(
\mathrm{MLP}_{\psi_{\mathrm{Score}}}
\left(
[\mathbf{q}_{ui}\Vert\Delta_{ui}]
\right)
\right),
\qquad i \in \mathcal{C}(u).
\end{aligned}
\label{eq:fusion-gate-v2}
\end{equation}
Finally, TempGate keeps the same inputs and gate architecture as ScoreGate, but adds a learnable positive temperature $\tau$ to control the sharpness of the interpolation:
\begin{equation}
g^{\mathrm{Temp}}_{ui}
=
\sigma
\left(
\frac{
\mathrm{MLP}_{\psi_{\mathrm{Temp}}}
\left(
[\mathbf{q}_{ui}\Vert\Delta_{ui}]
\right)
}{\tau}
\right),
\qquad
\tau=\exp(\rho),
\qquad i \in \mathcal{C}(u),
\label{eq:fusion-gate-v3}
\end{equation}
where $\rho$ is a learned scalar parameter. The exponential parameterization keeps $\tau$ positive. A small entropy regularizer discourages early gate saturation during training.

Table~\ref{tab:fusion-gate-ranking} reports the recommendation results for the three gate variants on Amazon-Book and Yelp2018 under Full, Global, and Local inference. Each dataset block begins with the reproduced baseline and its original selective replacement rule (Equation~\ref{eq:original}).

On Amazon-Book, all three gates achieve higher Recall@20 for Full than the reproduced baseline, with TempGate obtaining the best results. On Yelp2018, however, none of the gates achieves higher Full performance than the baseline. Interestingly, on both datasets, the gates lead to higher Global scores and lower Local scores, while Full outperforms both inference modes taken separately.

Overall, the learned gates suggest that combining local and global scores can be beneficial, although this does not consistently lead to higher ranking performance than the original scoring rule.

\begin{table*}[!t]
  \caption{ContextGNN performance with learned fusion gates. B is the reproduced baseline with the original Full scoring rule; RG, SG, and TG denote RepGate, ScoreGate, and TempGate, respectively.}
  \label{tab:fusion-gate-ranking}
  \setlength{\tabcolsep}{3pt}
  \centering
  \begin{adjustbox}{max width=\textwidth}
  \begin{tabular}{cccccccc}
    \toprule
    & \textbf{Fusion} & \multicolumn{3}{c}{\textbf{Recall@20}} & \multicolumn{3}{c}{\textbf{nDCG@20}} \\
    \cmidrule(lr){3-5} \cmidrule(lr){6-8}
     & & Full & Global & Local & Full & Global & Local \\
    \midrule
      \multirow{4}{*}{\rotateddataset{Amz-Book}} & B
      & $0.0427 \pm 0.0047$ & $0.0126 \pm 0.0037$ & $\mathbf{0.0429 \pm 0.0050}$
      & $0.0354 \pm 0.0038$ & $0.0102 \pm 0.0029$ & $\mathbf{0.0355 \pm 0.0040}$ \\
      \cmidrule(lr){2-8}
      & RG
      & $0.0446 \pm 0.0002$ & $0.0148 \pm 0.0028$ & $0.0103 \pm 0.0036$
      & $0.0366 \pm 0.0004$ & $0.0119 \pm 0.0020$ & $0.0067 \pm 0.0026$ \\
      & SG
      & $0.0456 \pm 0.0017$ & $0.0174 \pm 0.0052$ & $0.0261 \pm 0.0070$
      & $0.0375 \pm 0.0013$ & $0.0139 \pm 0.0041$ & $0.0180 \pm 0.0060$ \\
      & TG
      & $\mathbf{0.0461 \pm 0.0005}$ & $\mathbf{0.0206 \pm 0.0021}$ & $0.0206 \pm 0.0043$
      & $\mathbf{0.0377 \pm 0.0005}$ & $\mathbf{0.0165 \pm 0.0016}$ & $0.0149 \pm 0.0045$ \\
    \midrule
      \multirow{4}{*}{\rotateddataset{Yelp2018}} & B
      & $\mathbf{0.0535 \pm 0.0007}$ & $0.0161 \pm 0.0024$ & $\mathbf{0.0536 \pm 0.0011}$
      & $\mathbf{0.0427 \pm 0.0011}$ & $0.0130 \pm 0.0019$ & $\mathbf{0.0429 \pm 0.0014}$ \\
      \cmidrule(lr){2-8}
      & RG
      & $0.0534 \pm 0.0007$ & $\mathbf{0.0262 \pm 0.0043}$ & $0.0217 \pm 0.0046$
      & $\mathbf{0.0427 \pm 0.0006}$ & $\mathbf{0.0213 \pm 0.0035}$ & $0.0158 \pm 0.0031$ \\
      & SG
      & $0.0526 \pm 0.0009$ & $0.0248 \pm 0.0022$ & $0.0215 \pm 0.0091$
      & $0.0414 \pm 0.0008$ & $0.0201 \pm 0.0019$ & $0.0159 \pm 0.0066$ \\
      & TG
      & $0.0524 \pm 0.0014$ & $0.0236 \pm 0.0032$ & $0.0304 \pm 0.0067$
      & $0.0415 \pm 0.0015$ & $0.0194 \pm 0.0026$ & $0.0218 \pm 0.0053$ \\
    \bottomrule
  \end{tabular}%
  \end{adjustbox}
\end{table*}
\section{Can Contrastive Learning or Hard Negatives Improve Ranking? (RQ6)}

\subsection{Graph Contrastive Learning}
\label{sec:contrastive}

In this analysis, we test whether additional regularization of user and item representations changes ContextGNN's original behavior. Graph contrastive learning has been studied for recommendation~\cite{DBLP:journals/fcsc/YiWCXY26} and is also suggested as a possible improvement by the original ContextGNN authors~\cite{DBLP:conf/iclr/YuanZHNHSSHLLF25}. We consider Self-supervised Graph Learning (SGL)~\cite{DBLP:conf/sigir/WuWF0CLX21}, which perturbs the sampled graph through edge dropout, and eXtremely Simple Graph Contrastive Learning (XSimGCL)~\cite{DBLP:journals/tkde/YuXCCHY24}, which perturbs embeddings directly.

Particularly, we explore the contrastive loss coefficient and perturbation intensity, where the coefficient weights the auxiliary loss relative to the recommendation loss, while the perturbation intensity is the edge-drop probability for SGL and the embedding perturbation magnitude for XSimGCL. 

We adapt both methods to ContextGNN's mini-batch training. We compute the contrastive loss only for users and positive items in the supervised pairs, rather than all nodes in the sampled subgraph. A positive item contributes only if it appears in the sampled local item set, since its local representation is otherwise unavailable.

Regarding our SGL integration, the model constructs two edge-dropped views of each sampled mini-batch and applies the contrastive loss to the supervised users and positive items across these views. For XSimGCL, it uses ContextGNN's heterogeneous GraphSAGE backbone. The supervised ranking loss leverages the perturbed final-layer representations, while the contrastive view comes from an intermediate propagation layer. We keep four GNN layers, as in the baseline, and fix the contrastive layer to $l_{\mathrm{CL}}=2$ without further tuning. Both methods use a one-directional InfoNCE objective~\cite{DBLP:journals/corr/abs-1807-03748}, without a symmetric loss between the two views. We compute it separately for users and items: the representation of each anchor in the other view is its positive example, while other nodes of the same type in that view provide in-batch negatives.

For SGL, the selected contrastive loss coefficient is $\lambda_{\mathrm{CL}}=0.05$ on both datasets, with edge-drop rate $p=0.05$ on Yelp2018 and $p=0.20$ on Gowalla. For XSimGCL, both datasets use $\lambda_{\mathrm{CL}}=0.01$ and perturbation magnitude $\epsilon=0.05$.

\begin{table*}[!t]
  \caption{ContextGNN performance with graph contrastive learning (CL). Baseline is the reproduced model without graph contrastive learning.}
  \label{tab:contrastive-ranking}
  \setlength{\tabcolsep}{3pt}
  \centering
  \begin{adjustbox}{max width=\textwidth}
  \begin{tabular}{lccccccc}
    \toprule
    & \textbf{Graph CL} & \multicolumn{3}{c}{\textbf{Recall@20}} & \multicolumn{3}{c}{\textbf{nDCG@20}} \\
    \cmidrule(lr){3-5} \cmidrule(lr){6-8}
  & & Full & Global & Local & Full & Global & Local \\
    \midrule
      \multirow{3}{*}{\rotateddataset{Yelp2018}} & Baseline
      & $0.0535 \pm 0.0007$ & $0.0161 \pm 0.0024$ & $0.0536 \pm 0.0011$
      & $0.0427 \pm 0.0011$ & $0.0130 \pm 0.0019$ & $0.0429 \pm 0.0014$ \\
      \cmidrule{2-8}
      & SGL
      & $\mathbf{0.0538 \pm 0.0010}$ & $0.0153 \pm 0.0013$ & $\mathbf{0.0542 \pm 0.0007}$
      & $0.0429 \pm 0.0008$ & $0.0125 \pm 0.0011$ & $0.0433 \pm 0.0005$ \\
      & XSimGCL
      & $\mathbf{0.0538 \pm 0.0008}$ & $\mathbf{0.0165 \pm 0.0026}$ & $0.0541 \pm 0.0008$
      & $\mathbf{0.0430 \pm 0.0010}$ & $\mathbf{0.0134 \pm 0.0021}$ & $\mathbf{0.0434 \pm 0.0009}$ \\
    \midrule
      \multirow{3}{*}{\rotateddataset{Gowalla}} & Baseline
      & $0.1578 \pm 0.0129$ & $\mathbf{0.0213 \pm 0.0022}$ & $0.1576 \pm 0.0129$
      & $0.1136 \pm 0.0181$ & $\mathbf{0.0163 \pm 0.0023}$ & $0.1135 \pm 0.0180$ \\
      \cmidrule{2-8}
      & SGL
      & $\mathbf{0.1683 \pm 0.0069}$ & $0.0159 \pm 0.0021$ & $\mathbf{0.1683 \pm 0.0071}$
      & $\mathbf{0.1284 \pm 0.0105}$ & $0.0118 \pm 0.0017$ & $\mathbf{0.1285 \pm 0.0104}$ \\
      & XSimGCL
      & $0.1662 \pm 0.0032$ & $0.0183 \pm 0.0034$ & $0.1662 \pm 0.0030$
      & $0.1253 \pm 0.0051$ & $0.0138 \pm 0.0025$ & $0.1258 \pm 0.0053$ \\
    \bottomrule
  \end{tabular}%
  \end{adjustbox}
\end{table*}

Table~\ref{tab:contrastive-ranking} reports Full, Global, and Local results for these configurations. On Yelp2018, both methods yield Full Recall@20 and nDCG@20 close to the baseline, with little change in the relative performance of Full, Global, and Local. On Gowalla, both methods provide higher Full scores than the baseline, with SGL achieving the highest values for both metrics. Full and Local remain close, while Global is substantially weaker. Overall, higher Full scores do not consistently coincide with changes in its Local-aligned behavior.

\subsection{Hard Negative Mining}
\label{sec:negatives}

On a complementary level, we test the effect of harder negative samples on Global. Negative samples are non-interacted items treated as non-relevant during training. If they are too easy to distinguish from positive items, they may provide a weak learning signal. Thus, inspired by dynamic negative item sampling for top-$K$ collaborative filtering~\cite{DBLP:conf/sigir/ZhangCWY13}, we test whether highly scored negatives change Full's Local-aligned behavior.

The reproduced baseline uses a cross-entropy (CE) objective over the full item catalog, with observed user-item interactions as positives. We compare this objective with a binary cross-entropy (BCE) loss computed on positive and sampled negative user-item pairs. This allows explicit control over negative sampling.

We consider three BCE-based regimes. The first, ``BCE uniform'', samples negatives uniformly from the user-specific set of training-unseen items, excluding observed training interactions. This provides a reference to separate the effect of switching from CE to BCE from that of introducing harder negatives. The other two regimes use model-aware hard negative mining, selecting negatives that receive high scores from the model. In ``Global-aware'', training-unseen items are ranked using the Global score before the selective replacement step, and a negative is sampled from the top-50 candidates. In ``Local-aware'', eligible negatives are restricted to training-unseen items within the sampled local candidate set, ranked using the Local pair-wise score, and sampled from up to the top-20 candidates. These pool sizes are fixed, so the strategies differ in both candidate coverage and pool size, besides the scoring function. Both strategies fall back to uniform user-specific sampling when no eligible hard candidate is available.

We explore the hard negative ratio $h \in \{0.25, 0.75\}$ for each dataset and model-aware mining strategy. This ratio is the fraction drawn from the hard-negative pool; the rest are sampled uniformly. On Amazon-Book, the selected ratios are $h=0.75$ for Global-aware and $h=0.25$ for Local-aware; on Gowalla, these values are reversed. Hard negative mining is enabled only after a five-epoch warmup to avoid using poorly calibrated model scores. Although hard negative mining was activated from the sixth epoch in all 20 reported model-aware runs, post-warmup checkpoints failed to outperform the best warmup checkpoint in terms of validation Recall@20 for Full in 16 runs. The only exceptions were registered in four out of five runs with Global-aware mining on Gowalla.

\begin{table*}[!t]
  \caption{
  ContextGNN performance under different training regimes. CE is the reproduced cross-entropy baseline; BCE-U, BCE-G, and BCE-L use binary cross-entropy with uniform, Global-aware, and Local-aware negative sampling, respectively.}
  \label{tab:hard-negative-ranking}
  \setlength{\tabcolsep}{3pt}
  \centering
  \begin{adjustbox}{max width=\textwidth}
  \begin{tabular}{cccccccc}
    \toprule
    & \textbf{Regime} & \multicolumn{3}{c}{\textbf{Recall@20}} & \multicolumn{3}{c}{\textbf{nDCG@20}} \\
    \cmidrule(lr){3-5} \cmidrule(lr){6-8}
    & & Full & Global & Local & Full & Global & Local \\
    \midrule
      \multirow{4}{*}{\rotateddataset{Amz-Book}} & CE
      & $\mathbf{0.0427 \pm 0.0047}$ & $\mathbf{0.0126 \pm 0.0037}$ & $\mathbf{0.0429 \pm 0.0050}$
      & $\mathbf{0.0354 \pm 0.0038}$ & $\mathbf{0.0102 \pm 0.0029}$ & $\mathbf{0.0355 \pm 0.0040}$ \\
      \cmidrule(lr){2-8}
      & BCE-U
      & $0.0396 \pm 0.0006$ & $0.0072 \pm 0.0002$ & $0.0412 \pm 0.0004$
      & $0.0328 \pm 0.0005$ & $0.0056 \pm 0.0003$ & $0.0343 \pm 0.0004$ \\
      & BCE-G
      & $0.0367 \pm 0.0016$ & $0.0024 \pm 0.0003$ & $0.0363 \pm 0.0013$
      & $0.0302 \pm 0.0015$ & $0.0019 \pm 0.0004$ & $0.0298 \pm 0.0011$ \\
      & BCE-L
      & $0.0348 \pm 0.0014$ & $0.0036 \pm 0.0006$ & $0.0347 \pm 0.0016$
      & $0.0286 \pm 0.0014$ & $0.0028 \pm 0.0005$ & $0.0285 \pm 0.0016$ \\
    \midrule
      \multirow{4}{*}{\rotateddataset{Gowalla}} & CE
      & $\mathbf{0.1578 \pm 0.0129}$ & $\mathbf{0.0213 \pm 0.0022}$ & $\mathbf{0.1576 \pm 0.0129}$
      & $\mathbf{0.1136 \pm 0.0181}$ & $\mathbf{0.0163 \pm 0.0023}$ & $\mathbf{0.1135 \pm 0.0180}$ \\
      \cmidrule(lr){2-8}
      & BCE-U
      & $0.1467 \pm 0.0076$ & $0.0195 \pm 0.0067$ & $0.1481 \pm 0.0085$
      & $0.1083 \pm 0.0060$ & $0.0142 \pm 0.0048$ & $0.1101 \pm 0.0062$ \\
      & BCE-G
      & $0.1212 \pm 0.0028$ & $0.0048 \pm 0.0033$ & $0.1223 \pm 0.0026$
      & $0.0856 \pm 0.0057$ & $0.0031 \pm 0.0022$ & $0.0863 \pm 0.0057$ \\
      & BCE-L
      & $0.1252 \pm 0.0093$ & $0.0014 \pm 0.0010$ & $0.1255 \pm 0.0099$
      & $0.1032 \pm 0.0090$ & $0.0008 \pm 0.0004$ & $0.1032 \pm 0.0094$ \\
    \bottomrule
  \end{tabular}%
  \end{adjustbox}
\end{table*}

Table~\ref{tab:hard-negative-ranking} reports the complete results. With BCE uniform, Recall@20 for Full is lower than with CE, decreasing from $0.0427$ to $0.0396$ on Amazon-Book and from $0.1578$ to $0.1467$ on Gowalla. The same trend holds for nDCG@20. Furthermore, neither of the two hard negative mining strategies (Global-aware and Local-aware) achieves higher mean Full performance than BCE uniform. On Amazon-Book, both strategies obtain lower Full and Global scores than BCE uniform. On Gowalla, both regimes also generate lower Full scores than BCE uniform, and Global remains much weaker than in the CE baseline. Given the warmup and validation-based checkpoint selection, these results characterize the evaluated training and model-selection procedures rather than isolating the effect of active hard negative mining. Under this protocol, neither strategy changes the Local-aligned behavior of Full.
\section{Does Full-Local Similarity Hold for Low-Degree Users? (RQ7)}
\label{sec:generalization}

As a final evaluation, we test whether the baseline Full-Local similarity holds across different training user degrees. For each dataset, we use the first and third quartiles of training user degree to define three groups: ``low'' (at or below the first quartile), ``medium'' (above the first and at or below the third quartile), and ``high'' (above the third quartile). The thresholds are 18 and 44 for Amazon-Book and 10 and 28 for Gowalla.

Table~\ref{tab:user-degree} reports Recall@20 and nDCG@20 across the three user groups. For both metrics, Full and Local obtain similar results in every group, including users with fewer training interactions, whereas Global remains weaker. Thus, the Local-aligned behavior also holds for less active users in these datasets.

\begin{table}[!t]
  \caption{Recall@20 and nDCG@20 by training user-degree group. L, M, and H denote low-, medium-, and high-degree users, respectively.}
  \label{tab:user-degree}
  \setlength{\tabcolsep}{3pt}
  \centering
  \begin{adjustbox}{max width=\textwidth}
  \begin{tabular}{lccccccc}
    \toprule
    & \textbf{Degree} & \multicolumn{3}{c}{\textbf{Recall@20}} & \multicolumn{3}{c}{\textbf{nDCG@20}} \\
    \cmidrule(l{0.25em}r{0.25em}){3-5}
    \cmidrule(l{0.25em}r{0.25em}){6-8}
    & & Full & Global & Local & Full & Global & Local \\
    \midrule
    \multirow{3}{*}[2pt]{\rotateddataset{Amz-B}}
       & L & $\mathbf{0.0589 \pm 0.0051}$ & $\mathbf{0.0137 \pm 0.0038}$ & $\mathbf{0.0588 \pm 0.0052}$ & $\mathbf{0.0423 \pm 0.0039}$ & $0.0085 \pm 0.0024$ & $\mathbf{0.0422 \pm 0.0036}$ \\
       & M & $0.0457 \pm 0.0033$ & $0.0126 \pm 0.0036$ & $0.0455 \pm 0.0034$ & $0.0368 \pm 0.0027$ & $0.0093 \pm 0.0026$ & $0.0368 \pm 0.0029$ \\
       & H & $0.0205 \pm 0.0017$ & $0.0096 \pm 0.0024$ & $0.0209 \pm 0.0019$ & $0.0261 \pm 0.0025$ & $\mathbf{0.0125 \pm 0.0029}$ & $0.0266 \pm 0.0027$ \\
    \midrule
    \multirow{3}{*}[2pt]{\rotateddataset{Gowalla}}
       & L & $\mathbf{0.1901 \pm 0.0082}$ & $0.0171 \pm 0.0040$ & $\mathbf{0.1906 \pm 0.0075}$ & $0.1144 \pm 0.0073$ & $0.0101 \pm 0.0027$ & $0.1146 \pm 0.0068$ \\
       & M & $0.1730 \pm 0.0055$ & $0.0198 \pm 0.0041$ & $0.1727 \pm 0.0053$ & $0.1267 \pm 0.0067$ & $0.0140 \pm 0.0030$ & $0.1264 \pm 0.0066$ \\
       & H & $0.1219 \pm 0.0037$ & $\mathbf{0.0206 \pm 0.0034}$ & $0.1226 \pm 0.0036$ & $\mathbf{0.1332 \pm 0.0069}$ & $\mathbf{0.0249 \pm 0.0041}$ & $\mathbf{0.1352 \pm 0.0067}$ \\
    \bottomrule
  \end{tabular}
  \end{adjustbox}
\end{table}
\section{Discussion and Conclusion}

We reproduced ContextGNN for static top-$K$ recommendation and examined how its global and local branches contribute to Full inference (RQ1). Across the three tested datasets, the reproduced baseline shows similar Full and Local performance, while Global remains substantially weaker. This suggests limited complementary benefits from the original Full scoring rule under our evaluation protocol.

RQ2 distinguishes depth (which determines reachability) from width (which controls sampling among reachable candidates). At sufficient depth, wider contexts lead to higher Local scores; with limited coverage, score replacement may instead reduce ranking performance. Graph-derived features (RQ3) produce higher Global scores without substantially changing Full-Local similarity. Random features serve as a control. Then, we examined whether architectural and training choices could change these results. Alternative backbones (RQ4) remain sensitive to sampling depth. Learned fusion (RQ5) provides Full scores above both isolated modes, but does not consistently surpass the baseline. Contrastive learning and the evaluated hard negative mining protocol (RQ6) largely preserve Full-Local similarity. Finally, a user-degree analysis (RQ7) showed that the same pattern persists among users with different numbers of training interactions.

Overall, the reproduced ContextGNN baseline and many competitive variants behave primarily as local re-rankers in the static top-$K$ settings considered. Reliance on sampled candidates and limited complementary benefits of global scoring offer insights into (but do not fully explain) the performance gap with established recommenders. This does not imply that Local can rank the full catalog, or that equal contributions from both branches are desirable. Finally, we highlight that our findings are restricted to the evaluated static recommendation setting; extending the branch-level analysis to the primary temporal RelBench tasks would help assess whether this behavior holds in richer relational settings.

\begin{credits}
\subsubsection{\ackname} The authors acknowledge partial support from the following projects: LIFE Project: the itaLian system wide Frailty nEtwork’ - local code: T2-AN-12 (CUP D93C22000640001) and ACSOC	European Union’s Digital Europe Framework Programme, G.A. No. 101190248 - Advanced Cooperative SOC (ACSOC).

\subsubsection{\discintname}
The authors have no competing interests to declare that are relevant to the content of this article.

\subsubsection{GenAI Usage Disclosure.}
Generative AI tools were used only to refine the manuscript’s language and presentation, including grammar, wording, and minor stylistic edits, in accordance with conference policies. No AI-generated content contributed to the scientific ideas, research methodology, experimental design, or analysis of the results.

\end{credits}

\bibliographystyle{splncs04}
\bibliography{references}

\end{document}